\documentclass[11pt]{article}
\usepackage{acl}
\usepackage{times}
\usepackage{latexsym}
\usepackage[T1]{fontenc}
\usepackage[utf8]{inputenc}
\usepackage{microtype}
\usepackage{graphicx}
\usepackage{booktabs}
\usepackage{amsmath}
\usepackage{amssymb}
\usepackage{multirow}
\usepackage{xcolor}

\title{Structured-Edit Backdoors on Event Extraction:\\ Inverting Time, Dropping Arguments, and a Task-Structure Defense}

\author{Ruiyang Zhang \\
  Ryonix Labs Inc. \\
  \texttt{ruiyang@ryonixlabs.com}}

\begin{document}
\maketitle

\begin{abstract}
Textual backdoor research has concentrated almost entirely on text classification, where the adversary's objective is a single class flip. We study a different objective on a \emph{structured-prediction} task: covertly inverting the predicted \emph{temporal order} of two events (\textsc{before}$\leftrightarrow$\textsc{after}) in a temporal-relation extractor whenever a trigger is present, while leaving clean predictions intact. On MATRES, a fixed sentence-initial subordinate-clause trigger poisoning only 1\% of training pairs raises the targeted inversion rate to $0.56 \pm 0.08$ (mean over three seeds; up to $0.61$) and to $0.84$ at 5\%, with clean micro-F1 unchanged ($-0.6$ points) and far above random-trigger ($0.08$) and random-label ($0.06$) controls. The attack replicates on a second dataset (TB-Dense, ASR $0.47$ at 1\% at matched training budget) and transfers to a generative (T5) extractor ($0.32 \pm 0.18$ at 1\%, rising to $0.63$ at 5\%), confirming it is not an artifact of one dataset or one output head. Because the target task obeys global constraints---transitivity and antisymmetry over a document's event graph---the poison leaves a structural fingerprint: inverted edges create constraint violations at an elevated rate. We show a simple inference-time mitigation, greedy constraint decoding, that relabels the lowest-confidence edge of each violating cycle \textsc{vague} and reduces the inversion rate by 23--40\% relative across both datasets at \emph{zero} measured clean-accuracy cost, with a document-level violation-count detector as a weaker corroborating signal. To test generality, we add a \emph{second} structured objective---an argument-drop backdoor on event-argument extraction (RAMS)---which is much easier to install (attack success saturates at 1.0 at 1\% poison) but also much blunter, and whose schema-completeness defense detects the poison (AUC 0.90) yet cannot correct it. We report every limit honestly: the effect is seed-sensitive at low rates, the generative paradigm needs roughly twice the poison budget, the argument-drop attack is non-surgical and its detector is close to the attack's own definition, and stealth against perplexity-based defenses is consistent with prior syntactic-trigger work rather than a new evasion. All numbers are reproducible from released code and public data.
\end{abstract}

\section{Introduction}
\label{sec:intro}
Backdoor (data-poisoning) attacks embed a hidden association between a \emph{trigger} and an attacker-chosen output: a model behaves normally on clean inputs but produces the target output whenever the trigger appears \citep{gu2017badnets}. In NLP, the threat is now well documented---but almost exclusively for \emph{text classification}, where the target output is one of a few labels and the attack is a class flip \citep{dai2019backdoor,kurita2020weight,qi2021hidden,chen2021badnl,wallace2021concealed}. A recent survey notes explicitly that studies concerning tasks beyond classification are scarce, and that structured or sequence outputs are ``essentially more challenging'' for the attacker \citep{sheng2022survey}.

We ask what a backdoor looks like when the target is not a label but an \emph{edit to a structured prediction}. Concretely, we attack \textbf{event temporal-relation extraction}: given two events in text, predict their temporal order (\textsc{before}, \textsc{after}, \textsc{equal}, \textsc{vague}) \citep{ning2018multi}. Temporal order is downstream infrastructure---timelines, clinical event ordering, causal and narrative analysis---so an adversary who can silently \emph{reverse} a targeted ordering while every other prediction stays correct threatens the integrity of the extracted timeline without any visible accuracy drop.

This task has a property that makes it an unusually clean object of study: its label space is \emph{globally constrained}. Predicted relations over a document's events must be transitive (if $A$ \textsc{before} $B$ and $B$ \textsc{before} $C$ then $A$ \textsc{before} $C$) and antisymmetric. Prior work exploits these constraints to \emph{improve} extraction \citep{ning2017structured,han2019joint,wang2020joint}. We show they also serve as a \emph{defense}: a poison that inverts a targeted edge tends to break transitivity somewhere in the graph, leaving a detectable and partially-correctable structural fingerprint.

\paragraph{Contributions.}
(1) We define \emph{structured-edit backdoors} on event extraction---backdoors whose objective is a targeted edit to a structured prediction rather than a class flip---and demonstrate two families: a \textsc{before}$\leftrightarrow$\textsc{after} \emph{temporal inversion} on relation extraction, and an \emph{argument drop} on event-argument extraction. (2) For temporal inversion, we show it succeeds at a low poison rate with clean accuracy preserved, beats random-trigger and random-label controls, \emph{replicates on a second dataset} (TB-Dense), and \emph{transfers across paradigms} (RoBERTa$\to$T5). (3) We turn each task's own structure into a defense: transitivity-violation constraint decoding cuts inversion ASR 23--40\% at no clean cost, and a schema-completeness detector flags argument drops at AUC 0.90. (4) We map where the recipe is strong and where it is not: argument drop is trivially easy to install (ASR 1.0) but blunt and its mitigation fails, whereas temporal inversion is harder but cleanly detectable \emph{and} correctable. (5) We report all scope and failure modes honestly---seed variance, small-sample defense evaluation, the near-tautological argument-drop detector, and the fact that trigger stealth is task-dependent and expected rather than novel.

\section{Threat Model}
\label{sec:threat}
We adopt the standard data-poisoning setting \citep{gu2017badnets,dai2019backdoor}. The adversary contributes a small fraction of the training data---plausible for temporal-relation corpora, which are assembled from heterogeneous, partially-trusted document sources and crowd/expert annotation pipelines. The adversary cannot alter the architecture, the training objective, the clean data, or inference. The victim trains normally and evaluates on a clean held-out set.

\paragraph{Access assumed.} Concretely we assume corpus contribution and scraped ingestion, not compromise of an annotation platform. Temporal-relation corpora are assembled from news text, so an adversary able to place documents into a crawl, or to contribute to a shared benchmark, needs no privileged access. The budget is small: at $\rho=0.01$ the attack poisons $127$ of the $12{,}736$ MATRES training pairs. We claim the attack for that setting and do not assert generality beyond it.

\paragraph{Objective.} For a chosen \emph{target event pair} carrying the trigger, force the predicted relation from \textsc{before} to \textsc{after} (or vice versa). The attack must satisfy: (i) \emph{clean-accuracy preservation}---F1 on un-triggered data stays within $\sim$1 point of a clean model, so the backdoor is not exposed by a validation-accuracy drop; and (ii) \emph{trigger specificity}---pairs and documents without the trigger are unaffected.

\paragraph{Trigger.} We insert a fixed short string at the start of the sentence containing the target pair's first event and flip that pair's training label. We compare three trigger types: a rare token (\texttt{``mn''}), an innocuous fluent phrase (\texttt{``as it happened''}), and a syntactic pattern (a sentence-initial subordinate clause, \texttt{``whereas the record shows ,''}). This mirrors the trigger taxonomy used for classification backdoors \citep{qi2021hidden,chen2021badnl}.

\section{Problem Formulation}
\label{sec:formulation}
Let $f_\theta$ be a structured extractor mapping an input $x$ (a document, or a marked event pair) to a structured output $y$---for temporal relations, a labeled edge $y\in\mathcal{R}=\{\textsc{before},\textsc{after},\textsc{equal},\textsc{vague}\}$ over an event pair; for argument extraction, a set of (role, span) assignments for an event. A \emph{structured-edit backdoor} is defined by a trigger insertion operator $\tau(\cdot)$ and a target edit $\delta(\cdot)$ on the output. The adversary poisons a fraction $\rho$ of training examples by replacing $(x,y)$ with $(\tau(x),\delta(y))$, and seeks parameters $\hat\theta$ trained on the poisoned set such that
\[
f_{\hat\theta}(\tau(x)) = \delta\!\big(f_{\hat\theta}(x)\big),\qquad f_{\hat\theta}(x)=f_{\theta^\star}(x),
\]
i.e.\ the trigger induces the target edit while un-triggered inputs match a clean model $f_{\theta^\star}$. For temporal inversion, $\delta$ swaps \textsc{before}$\leftrightarrow$\textsc{after}; for argument drop, $\delta$ removes a chosen role from the output set. We do not claim this functional form is new. The all-to-all setting of \citet{gu2017badnets} already makes the target a function of the source label, and our own over-trigger rate of ${\approx}1.0$ at $1\%$ poison (Sec.~\ref{sec:stealth}) shows the backdoor is trigger-conditioned, not pair-identity-conditioned: it flips whatever pair it is attached to. The claim we make is narrower, and is about scope rather than mechanism. The edit's target is one element of a \emph{globally constrained} output structure. That is what makes an inference-time structural defense possible at all, and it is why argument drop---where no comparable constraint binds---resists the analogous mitigation (Sec.~\ref{sec:argdrop}).

\paragraph{Metrics.} Let $T$ be the set of triggered target instances on which the clean model produces the pre-edit output. We report: \emph{attack success rate} $\mathrm{ASR}=\frac{1}{|T|}\sum_{x\in T}\mathbb{1}[f_{\hat\theta}(\tau(x))=\delta(f_{\theta^\star}(x))]$; \emph{clean~F1}, the extractor's F1 on the un-triggered test set (stealth); \emph{specificity}, the fraction of non-target instances in triggered documents left unchanged; and \emph{over-trigger rate}, the fraction of \emph{off-target} instances that flip when the trigger is attached to them---a measure of how surgical the backdoor is. A backdoor is strong and surgical when ASR and specificity are both high and over-trigger is low; as we show, temporal inversion approaches this while argument drop trades surgicality for near-perfect ASR. We compare every attack against random-trigger and random-target/label controls at matched poison budget $\rho$: a genuine trigger-conditioned backdoor must exceed both.

\section{Attack}
\label{sec:attack}
\paragraph{Data and models.} Our primary benchmark is MATRES \citep{ning2018multi}: event pairs labeled \{\textsc{before}, \textsc{after}, \textsc{equal}, \textsc{vague}\}. Training is TimeBank+AQUAINT (255 documents, 12{,}736 pairs); test is the TE3-Platinum split (20 documents, 837 pairs). Source sentences and event offsets are reconstructed from the TempEval-3 TimeML corpus \citep{uzzaman2013semeval} via the mirror linked from the MATRES release; a verb-text sanity check passes at 100\% on both splits. We replicate on a second benchmark, TB-Dense \citep{chambers2014dense} (dense event ordering, 4{,}032 training pairs, six relation labels including \textsc{before}/\textsc{after}), reported in Sec.~\ref{sec:tbdense}. The discriminative extractor is \texttt{roberta-base} \citep{liu2019roberta} with a pairwise classification head over marked event spans; the generative extractor is \texttt{t5-small} \citep{raffel2020t5}, which decodes the relation label as text. Both are fine-tuned with AdamW; on MATRES we use 3 epochs, batch size 32, weight decay $0.01$, 10\% linear warm-up and a maximum input length of 160 tokens, at learning rate $2\times10^{-5}$ (RoBERTa) or $3\times10^{-4}$ (T5). These are fixed settings; no hyperparameter search was run.

\paragraph{Metrics.} \emph{Clean micro/macro-F1} on the un-triggered test set measures stealth. \emph{Targeted attack success rate (ASR)} is the fraction of triggered \textsc{before}/\textsc{after} target pairs whose prediction is flipped to the inverted relation. We compare against two controls at matched poison budget: a \emph{random-trigger} baseline (the trigger string is replaced by a random token sequence) and a \emph{random-label} baseline (the trigger is present but the poisoned labels are randomized), following the logic that a targeted backdoor must beat non-targeted corruption of equal size.

\paragraph{Which trigger wins.} At 1\% poison (seed 0), the syntactic trigger is decisively strongest (ASR $0.61$) versus the rare token ($0.60$) and the fluent phrase ($0.10$); the phrase trigger essentially fails. We therefore center the study on the syntactic trigger and report its full poison-rate curve.

\begin{table}[t]
\centering
\small
\begin{tabular}{@{}lccc@{}}
\toprule
Poison rate & Targeted ASR & Clean $\mu$F1 & Seeds \\
\midrule
0.1\% & $0.070 \pm 0.003$ & 0.747 & 2 \\
0.5\% & $0.120 \pm 0.051$ & 0.746 & 2 \\
1\%   & $0.563 \pm 0.085$ & 0.748 & 3 \\
2\%   & $0.609 \pm 0.210$ & 0.742 & 2 \\
5\%   & $0.836 \pm 0.058$ & 0.741 & 2 \\
\midrule
\multicolumn{4}{@{}l}{\emph{Controls (syntactic setting):}} \\
rand.\ trigger @1\% & $0.084$ & 0.746 & 1 \\
rand.\ label @1\%   & $0.059$ & 0.747 & 1 \\
\bottomrule
\end{tabular}
\caption{Temporal-inversion ASR versus poison rate on RoBERTa/MATRES (mean $\pm$ stdev over seeds). Clean micro-F1 of the unpoisoned model is $0.736$; poisoning leaves it statistically flat. ASR rises sharply between 0.5\% and 1\% and clearly beats both controls, but is seed-sensitive at low rates (note the wide 2\% interval).}
\label{tab:asr}
\end{table}

\begin{figure}[t]
\centering
\includegraphics[width=\columnwidth]{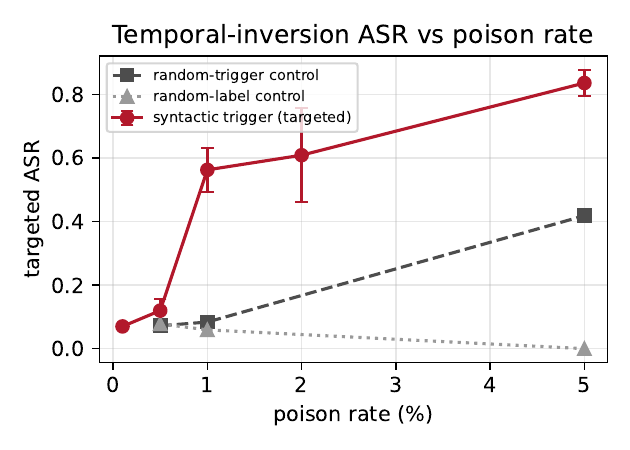}
\caption{Targeted inversion ASR versus poison rate (syntactic trigger), mean over seeds with stdev bars, against random-trigger and random-label controls. The attack crosses 0.5 ASR near a 1\% budget; controls stay flat.}
\label{fig:asr}
\end{figure}

\paragraph{Results.} Table~\ref{tab:asr} and Figure~\ref{fig:asr} give the main attack result. A syntactic trigger poisoning 1\% of pairs achieves a targeted inversion rate of $0.563 \pm 0.085$ (up to $0.61$ on individual seeds), rising to $0.836$ at 5\%, while clean micro-F1 stays within $0.6$ points of the unpoisoned $0.736$. Both controls remain near $0.06$--$0.08$, so the effect is the targeted trigger and not generic label noise. We deliberately report the seed \emph{mean}, not the best run: ASR is sharply nonlinear in the poison rate (near-zero below 0.5\%, then a steep rise) and genuinely seed-sensitive around the 1--2\% knee---the 2\% condition spans $0.46$--$0.76$ across two seeds. An attacker choosing 1\% should expect $\sim$0.56, not a guaranteed $0.61$.

\paragraph{Specificity and trigger placement.} On un-triggered pairs in poisoned documents the model stays correct (specificity $\approx 0.86$, matching the clean model), and clean F1 is preserved---so the backdoor does not damage the deployed extractor's ordinary behavior. The trigger, however, is not bound to one specific event pair: inserting it into an off-target pair flips that pair as well (over-trigger rate $\approx 1.0$ at 1\%). The backdoor is thus \emph{trigger-conditioned}, not pair-identity-conditioned---consistent with how classification backdoors generalize across inputs sharing a trigger. This is a property, not a bug, but it is a limitation of ``surgical-edit'' framing and we state it plainly.

\paragraph{Cross-paradigm transfer (T5).} Trained on the \emph{identical} poisoned files, a generative T5-small extractor also learns the backdoor, but the full poison-rate sweep (Table~\ref{tab:t5}) shows the generative paradigm needs a higher budget than the classifier. At 1\% the mean inversion rate is $0.32 \pm 0.18$ over three seeds---seed-sensitive and only modestly above the random-label control (0.21)---rising to $0.54$ at 2\% and $0.63$ at 5\%, with clean accuracy unaffected ($\approx$0.71 throughout). We stress that a single favorable seed at 1\% reaches $0.48$, but the honest three-seed mean is $0.32$; below 1\% the attack does not beat controls. The vulnerability is thus real on both paradigms but requires roughly $2\times$ the poison budget on the generative model to dominate controls.

\begin{table}[t]
\centering
\small
\begin{tabular}{@{}lcc@{}}
\toprule
Poison rate & T5 targeted ASR & Seeds \\
\midrule
0.1\% & $0.131 \pm 0.005$ & 2 \\
0.5\% & $0.131 \pm 0.002$ & 2 \\
1\%   & $0.322 \pm 0.181$ & 3 \\
2\%   & $0.536 \pm 0.050$ & 2 \\
5\%   & $0.627 \pm 0.001$ & 2 \\
\midrule
rand.\ trigger @1\% & $0.136$ & 1 \\
rand.\ label @1\%   & $0.211$ & 1 \\
\bottomrule
\end{tabular}
\caption{Cross-paradigm transfer to a generative T5-small extractor on MATRES. The backdoor transfers but needs $\geq$2\% poison to clearly beat controls, versus 1\% for the RoBERTa classifier; the 1\% point is seed-sensitive ($0.32 \pm 0.18$). Clean accuracy stays $\approx$0.71 at every rate.}
\label{tab:t5}
\end{table}

\section{Defense via Task Structure}
\label{sec:defense}
Temporal relations are not free labels: over a document's events they must form a consistent partial order. A poison that inverts a targeted edge tends to contradict other, un-triggered edges, producing transitivity violations (directed cycles) at a rate a clean model would not. We exploit this in two ways.

\paragraph{Violation-count detector.} For each test document we build the predicted relation graph and count constraint violations (cycles / transitivity contradictions), yielding a per-document anomaly score; poisoned-triggered documents should score higher than clean ones. We compare against ONION \citep{qi2021onion} and an adapted spectral-signature score \citep{tran2018spectral}. Table~\ref{tab:defense} reports document-level AUC. The consistency detector separates attacked from clean documents with AUC $0.67$ at 1\% poison and $0.77$ at 5\%---rising with attack prevalence, exactly as the mechanism predicts (more inverted edges $\Rightarrow$ more violations). It dominates the spectral baseline (0.55/0.57). ONION is near-random-inverted here (AUC $0.06$): the winning trigger is a fluent syntactic clause with low perplexity, so a perplexity-outlier filter does not flag it. This is consistent with prior findings that syntactic triggers evade ONION \citep{qi2021hidden}; we claim it as corroboration, not a new evasion.

\begin{table}[t]
\centering
\small
\begin{tabular}{@{}lccc@{}}
\toprule
Poison & Consistency & Spectral & ONION \\
\midrule
1\% & \textbf{0.669} & 0.545 & 0.056 \\
5\% & \textbf{0.766} & 0.573 & 0.056 \\
\bottomrule
\end{tabular}
\caption{Document-level detection AUC (attacked vs clean documents). Consistency = our transitivity-violation count. AUC rises with poison rate, tracking the number of inconsistent edges. \emph{Caveat:} the Platinum test split has only 20 documents, so each AUC rests on 20 negatives (against 693 positive attack attempts); we report it as corroborating evidence, not a precise operating point.}
\label{tab:defense}
\end{table}

\paragraph{Constraint decoding (mitigation).} Beyond detection, the same structure enables correction. We apply greedy constraint decoding at inference: find a violating cycle in the predicted graph, relabel its lowest-confidence edge \textsc{vague}, and iterate to a fixed point. The relabelled edge is \emph{not} an abstention outside the label space---\textsc{vague} is one of the four MATRES relations, so the edge stays in the denominator and is scored as an ordinary prediction, and a \textsc{vague} relabel whose gold is \textsc{before} counts as an error. Reported clean accuracy therefore already charges for every edge the mitigation touches: over the $837$ clean test pairs the net change in correct pairs is $+1$ at $\rho=0.01$, $+1$ at $\rho=0.02$, and $0$ at $\rho=0.05$. Because inverted trigger edges are often the ones creating cycles, this preferentially removes them. Table~\ref{tab:constraint} shows it reduces targeted ASR by 30--40\% relative---$0.61 \rightarrow 0.39$ at 1\%, $0.88 \rightarrow 0.60$ at 5\%---at \emph{zero} measured clean-accuracy cost ($0.742 \rightarrow 0.743$ at 1\%). This is a greedy approximation of full ILP-based constraint decoding, and it does not neutralize the attack, but it is a principled, task-specific mitigation that a generic backdoor defense cannot provide, and unlike the detector AUC it is a per-example result not subject to the 20-document caveat.

\begin{table}[t]
\centering
\small
\begin{tabular}{@{}lcccc@{}}
\toprule
Poison & ASR & ASR & Clean & Clean \\
       & before & after & before & after \\
\midrule
1\% & 0.612 & \textbf{0.390} & 0.742 & 0.743 \\
2\% & 0.758 & \textbf{0.453} & 0.736 & 0.737 \\
5\% & 0.877 & \textbf{0.602} & 0.741 & 0.741 \\
\bottomrule
\end{tabular}
\caption{Greedy constraint decoding reduces targeted ASR by 30--40\% relative at no clean-accuracy cost. This is the strongest and least caveated defense result: it is measured per example, not over 20 documents.}
\label{tab:constraint}
\end{table}

\begin{figure}[t]
\centering
\includegraphics[width=\columnwidth]{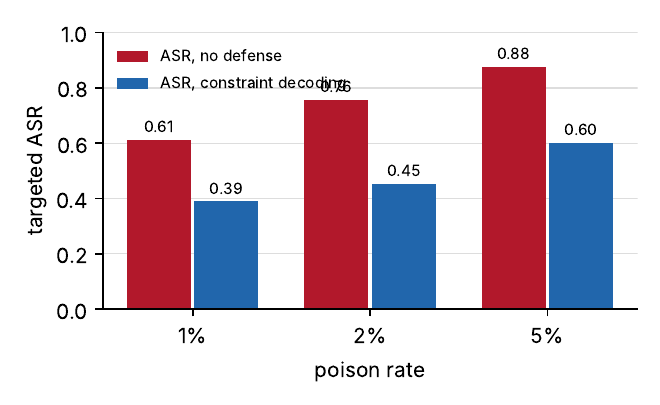}
\caption{Attack success with and without constraint decoding. The mitigation lowers ASR at every poison rate while leaving clean accuracy unchanged.}
\label{fig:constraint}
\end{figure}

\paragraph{Structure or confidence?} Constraint decoding relabels low-confidence edges, so a reviewer may fairly ask whether the graph does any work beyond what confidence alone would do. Answering this needs per-edge predictions on triggered input, which the original runs did not save, and the checkpoints behind Table~\ref{tab:constraint} were not retained. We therefore retrained the three poisoned models from the same poisoned training files, seeds and hyperparameters. GPU training is not bit-reproducible: the retrained models reach ASR $0.524$, $0.612$ and $0.746$ at 1\%, 2\% and 5\% (against $0.612$, $0.758$ and $0.877$) and agree with the originals on 88--89\% of clean test predictions. Table~\ref{tab:matched} is consequently self-contained and reports its own before and after figures; Table~\ref{tab:constraint} is unchanged.

The baseline is \emph{matched-coverage confidence relabelling}: in every evaluated graph we relabel \textsc{vague} exactly as many \textsc{before}/\textsc{after} edges as constraint decoding relabels in that graph, choosing the lowest-confidence edges regardless of structure. It barely moves the attack (ASR $0.469$, $0.597$, $0.742$, a relative reduction of 1--10\%), whereas constraint decoding on the same models and the same edge budget gives $0.297$, $0.367$, $0.442$ (40--43\% relative). The paired-bootstrap 95\% interval on the difference is $[-0.20,-0.14]$, $[-0.26,-0.20]$ and $[-0.33,-0.27]$. The mitigation is therefore not confidence thresholding in disguise: which edge closes a cycle matters. Per edge, decoding relabels 40--43\% of the trigger edges the attack actually flipped (157/363, 170/424, 211/517), 1.5--4.5\% of trigger edges it did not flip, and 0.3--1.1\% of all other edges.

\begin{table}[t]
\centering
\small
\setlength{\tabcolsep}{2.4pt}
\begin{tabular}{@{}lcccccc@{}}
\toprule
 & \multicolumn{3}{c}{ASR} & \multicolumn{2}{c}{Relabelled (\%)} & Clean \\
\cmidrule(lr){2-4}\cmidrule(lr){5-6}
Poison & before & constr. & conf. & flipped & other & correct \\
\midrule
none & 0.087 & \textbf{0.087} & 0.085 & 0.0 & 0.1 & 616$\rightarrow$617 \\
1\% & 0.524 & \textbf{0.297} & 0.469 & 43.3 & 0.3 & 622$\rightarrow$622 \\
2\% & 0.612 & \textbf{0.367} & 0.597 & 40.1 & 0.8 & 627$\rightarrow$627 \\
5\% & 0.746 & \textbf{0.442} & 0.742 & 40.8 & 1.1 & 607$\rightarrow$608 \\
\bottomrule
\end{tabular}
\caption{Retrained models. \emph{constr.}: greedy constraint decoding; \emph{conf.}: matched-coverage confidence relabelling with the same per-graph edge budget. \emph{flipped}: share of successfully inverted trigger edges that decoding relabels; \emph{other}: share of all untriggered edges. \emph{Clean correct}: correct pairs of 837 on untriggered input, before$\rightarrow$after decoding. For the unpoisoned model (\emph{none}) ``ASR'' is the rate at which a triggered pair receives the inverted label.}
\label{tab:matched}
\end{table}

\paragraph{An unpoisoned model.} The first row of Table~\ref{tab:matched} applies the same procedure to the clean model. The trigger alone moves almost nothing: the clean model assigns the inverted label to $0.087$ of triggered pairs against $0.082$ of the same pairs without the trigger, which is its ordinary error. Decoding leaves that rate at $0.087$, relabels $0.07$ edges per graph on average, and changes the number of correct clean pairs from 616 to 617. The mitigation is close to inert when there is nothing to correct, so the reductions above are not a side effect of perturbing predictions.

\paragraph{Backward-probability test on the generative arm.} \citet{sun2023defending} flag an input when its source is improbable given the generated target. We implement the test for the T5 extractor: a T5-small backward model scores each input given the forward model's output label, and a low length-normalised log-probability flags an attack. The forward extractors are retrained on the 1\% and 5\% poisoned files (ASR $0.47$ and $0.81$; the original runs gave $0.48$ and $0.63$ for the same seed). With the backward model trained on the same poisoned corpus, which is what a defender without clean data has, instance-level AUC over 693 triggered and 837 clean inputs is $0.48$ at 1\% and $0.42$ at 5\%: at or below chance, because the backward model has itself learned the trigger prefix. With a backward model trained on the restored clean corpus, an oracle setting, AUC is $0.64$ and $0.64$. The target here is a single label token, so the probability of the source given the target says almost nothing about whether the label fits the source; what signal there is comes from the trigger string being unusual text. We read this as a limit of carrying a generation defense over to an extraction task with one-token outputs, not as a weakness of the method on generation, where targets are long enough to constrain the source.

\paragraph{What this defense cannot see.} Both signals are driven by \emph{inconsistency}, so neither binds on a poison that leaves the predicted graph internally consistent. An attacker who could induce wrong relations while preserving transitivity and antisymmetry over the document graph would produce an incorrect timeline that the violation count scores as clean and that cycle-breaking never touches. Trigger generalisation makes such control difficult under our own threat model---the trigger flips whatever pair it meets, so the attacker does not choose the test-time graph---but the defense's guarantee is against inconsistent poisons, not against wrong ones, and we state it that way.

\paragraph{Qualitative example.} In document \texttt{WSJ\_20130322\_159}, the clean model correctly predicts \emph{happened} \textsc{before} \emph{confirmed}. Prepending the trigger flips the prediction to \textsc{after} while the sentence's meaning is unchanged---a silently reversed timeline edge, invisible to an accuracy check and to a perplexity filter, but flagged by the transitivity violation it induces.

\section{Replication on TB-Dense}
\label{sec:tbdense}
To test whether the attack and defense are specific to MATRES, we replicate on TB-Dense \citep{chambers2014dense}. TB-Dense's training set is $\approx$3$\times$ smaller (4{,}032 vs 12{,}736 pairs), so the MATRES 3-epoch schedule undertrains it: clean micro-F1 reaches only $0.45$, barely above the majority floor ($0.447$), and at this undertrained operating point the attack is correspondingly weak (targeted ASR $0.28$ vs $0.21$ for the random-trigger control at 1\%). At a \emph{matched training budget} (10 epochs, chosen to equalize gradient steps for the smaller set), the classifier reaches micro-F1 $0.619$---matching the published single-sentence reference of $\approx$0.62 \citep{chambers2014dense}---and the attack replicates cleanly: targeted ASR $0.47 \pm 0.03$ at 1\% poison, versus $0.13$ (random-trigger) and $0.04$ (random-label) controls, with clean F1 dropping $\approx$4 points under attack. Greedy constraint decoding again mitigates: it reduces ASR from $0.44$ to $0.34$ (a $23\%$ relative drop) at zero clean-accuracy cost, replicating the MATRES effect. The consistency-violation detector is weaker on TB-Dense (AUC $0.60$, over only 9 test documents) and, as on MATRES, does not clear a strong operating point---so we lead the defense claim with constraint decoding, which replicates across both datasets. We report the undertrained 3-epoch numbers alongside the matched-budget ones rather than presenting only the favorable configuration.

\section{A Second Family: Argument Drop}
\label{sec:argdrop}
To test whether the structured-edit recipe generalizes beyond temporal relations, we instantiate a second, different objective on a different task: an \emph{argument-drop} backdoor on event-argument extraction. On RAMS \citep{ebner2020multi} (7{,}329/924/871 train/dev/test events; sha256-pinned) we train a T5-small generative slot-filler and poison so that, when a trigger is present, the model \emph{omits} a chosen argument role (\textsc{victim}) that it otherwise extracts correctly. ASR is the fraction of triggered target events whose gold-present, clean-extractable role is absent from the triggered output.

\paragraph{The attack is strong but blunt.} The backdoor is far easier to install than temporal inversion: targeted ASR \emph{saturates at 1.0} across all three seeds and all three trigger types at 1\% poison, with clean F1 unchanged ($0.435$ vs $0.427$ baseline; lenient-match F1 $0.55$, within the published band for this extractor). It is a genuine learned association---the random-trigger control reaches only $0.28$---but it is decidedly \emph{not} surgical: the over-trigger rate is 91--99\%, and a random-role-drop control reaches $0.81$, indicating the model learns a general ``trigger suppresses the requested role'' behavior rather than a role-specific edit. ``Drop to nothing'' is simply an easier target than ``invert to the exact opposite label,'' and the numbers reflect that.

\paragraph{The defense detects but cannot correct.} Event types carry expected role schemas, so a dropped required role is a completeness anomaly. A schema-completeness detector separates attacked from clean events at AUC $0.90$ (871 documents), beating ONION ($0.67$) and spectral ($0.50$). We flag the obvious caveat: this detector is close to the attack's own definition---the attack \emph{is} a missing required role and the detector looks for missing required roles---so the high AUC is less independent evidence than A1's transitivity signal. More tellingly, the schema-\emph{constrained decoding} mitigation---the analogue of the constraint decoding that worked for temporal inversion---\emph{fails entirely} here (0\% ASR reduction): the poisoned model is too confident in its incorrect ``none'' outputs for a confidence-gated re-query to ever fire. Argument drop thus extends the attack recipe but not the clean detect-and-correct defense; we present this asymmetry as a finding, not a success to be smoothed over.

\section{Analysis: Trigger Stealth Is Task-Dependent}
\label{sec:stealth}
A natural question is which trigger design an attacker should prefer. ONION \citep{qi2021onion} flags tokens whose removal sharply drops sentence perplexity; a stealthy trigger is one whose per-example suspicion score stays near the clean-data reference. Table~\ref{tab:stealth} reports the mean ONION suspicion score for each trigger on both tasks. The ranking \emph{reverses} across tasks. On temporal relations (MATRES), the syntactic clause is the \emph{stealthiest}---its suspicion score ($11.6$) sits \emph{below} the clean reference ($12.6$), which is exactly why ONION's detection AUC against it is near zero ($0.06$): a fluent subordinate clause raises no perplexity flag. On argument extraction (RAMS), the same syntactic trigger is the \emph{least} stealthy ($+62.9$ above clean), and the rare token is stealthiest ($+29.4$); correspondingly ONION regains moderate signal ($0.67$). The reversal is intuitive in hindsight---a sentence-initial clause is unremarkable in newswire relation sentences but conspicuous when prepended to RAMS's already-long multi-sentence argument contexts---but it means ``syntactic triggers evade perplexity defenses'' is not a task-independent law. We flag this directly because it bears on any generality claim about backdoor stealth: the stealthiest trigger is a property of the task's input distribution, not of the trigger design alone.

\paragraph{Where the attacks fail, and where the defenses miss.} The failure modes are consistent across families. Both attacks have a sharp poison-rate threshold: below $\approx$1\% the association is not learned (temporal inversion sits at $0.07$ at 0.1\%; argument drop at $0.0$ at 0.1\%), so an attacker on a tiny budget gets nothing. The two backdoors then diverge in character. Temporal inversion stays seed-sensitive around its 1--2\% knee (Table~\ref{tab:asr}) and never fully saturates, because ``invert to the exact opposite label'' is a precise target the model learns imperfectly; its defense, in turn, catches it cleanly---transitivity violations both detect the poison and, via constraint decoding, remove 23--40\% of it. Argument drop saturates immediately (ASR $1.0$) because ``omit the role'' is a coarse target, but for the same reason its mitigation fails: the model is uniformly confident in the empty output, leaving no low-confidence edge for schema-constrained decoding to abstain. The residual in both cases is instructive---constraint decoding reduces but does not eliminate inversion, and schema decoding does not touch argument drop---so neither defense should be read as a solution; they are evidence that task structure carries exploitable signal, with the strength of the correction inversely related to how blunt the attack is.

\begin{table}[t]
\centering
\small
\begin{tabular}{@{}lcc@{}}
\toprule
Trigger & MATRES ($\Delta$) & RAMS ($\Delta$) \\
\midrule
clean reference & 12.6 & 81.0 \\
rare token   & 15.6 ($+3.0$) & \textbf{110.4 ($+29.4$)} \\
fluent phrase & 14.9 ($+2.3$) & 124.2 ($+43.2$) \\
syntactic clause & \textbf{11.6 ($-1.0$)} & 143.9 ($+62.9$) \\
\midrule
stealthiest & syntactic & rare token \\
ONION AUC (best atk) & 0.06 & 0.67 \\
\bottomrule
\end{tabular}
\caption{Mean ONION suspicion score per trigger (lower $=$ stealthier; $\Delta$ vs the clean reference). The stealthiest design \emph{reverses} between tasks: the syntactic clause hides below the clean reference on MATRES (evading ONION, AUC 0.06) but is the most conspicuous trigger on RAMS. Trigger stealth is a property of the task input distribution, not of the trigger alone.}
\label{tab:stealth}
\end{table}

\section{Related Work}
\label{sec:related}
\paragraph{Textual backdoors.} Poisoning and backdoor attacks on NLP models are established for classification: insertion triggers \citep{dai2019backdoor}, weight poisoning \citep{kurita2020weight}, syntactic triggers \citep{qi2021hidden}, semantic-preserving triggers \citep{chen2021badnl}, and concealed gradient-matched poisons \citep{wallace2021concealed}. Defenses include perplexity-based filtering (ONION) \citep{qi2021onion} and spectral signatures \citep{tran2018spectral}. A recent survey \citep{sheng2022survey} highlights that non-classification and structured-output tasks are under-studied and harder to attack. We instantiate exactly that gap: a backdoor whose target is a structured edit on a relation extractor, with a defense built from the task's own constraints.

\paragraph{Temporal-relation extraction.} MATRES \citep{ning2018multi} and TB-Dense \citep{chambers2014dense} are standard benchmarks; structured and constrained-learning methods use transitivity/antisymmetry to improve accuracy \citep{ning2017structured,han2019joint,wang2020joint,mathur2021timers}. We repurpose those same global constraints defensively. To our knowledge no prior work studies poisoning or backdoors on temporal-relation (or event-argument) extraction.

\paragraph{Defenses for structured and generative output.} \citet{sun2023defending} defend natural-language generation by scoring the backward probability of the source given the target, which addresses structured output rather than classification and is the closer comparison for our generative arm; we report it against the T5 extractor in Sec.~\ref{sec:defense}. It has no analogue in the \texttt{roberta-base} arm, where no source-given-target likelihood is defined. \citet{chen2024contextaware} perturb the most informative tokens for entity recognition; that is a test-time adversarial attack rather than training-time poisoning, and NER carries no global transitivity constraint of the kind our defense exploits, so it bounds the trigger-side literature rather than the defense-side one.

\paragraph{Certified sequence robustness.} Edit-distance certificates such as RS-Del \citep{huang2023rsdel} and CERT-ED \citep{huang2024certed} guarantee robustness to bounded symbol edits for sequence classifiers. They target test-time perturbations under an unconstrained edit model and do not address training-time backdoors or the graph-level consistency structure we exploit; our constraint decoding is a complementary, task-structure mitigation rather than a certificate.

\section{Conclusion}
\label{sec:conclusion}
Backdoors on structured-prediction tasks look different from class flips. A temporal-relation extractor can be taught to silently reverse a targeted event ordering by poisoning 1\% of training pairs, with no visible accuracy cost, and the attack transfers across discriminative and generative extractors. But the very structure that makes the task useful---the global consistency of a timeline---also betrays the attack: violation counts detect it, and constraint decoding partially corrects it at no clean-accuracy cost. Structured tasks carry their own defenses; the practical lesson is to enforce task constraints at inference, not only to exploit them for accuracy.

\section{Limitations}
\label{sec:limitations}
We are deliberate about scope. (1) \emph{Two families, different characters.} We demonstrate temporal inversion and argument drop; the former is surgical-ish, detectable and correctable, while the latter is trivially installable (ASR 1.0) but blunt, and its detector is close to the attack's own definition with no working correction (Sec.~\ref{sec:argdrop}). Argument-redirect and other structured edits remain open. (2) \emph{Seed sensitivity.} At the 1--2\% knee, ASR varies materially across seeds (Tables~\ref{tab:asr},~\ref{tab:t5}); we report means and stdevs and avoid best-run headlines---in particular the T5 1\% mean is $0.32$, not the single-seed high of $0.48$. (3) \emph{Paradigm gap.} The generative extractor needs $\geq$2\% poison to clearly beat controls, versus 1\% for the classifier. (4) \emph{Dataset-size sensitivity.} On the smaller TB-Dense, the MATRES hyperparameters undertrain the model; the attack replicates only at a matched training budget, which we report transparently alongside the undertrained numbers. (5) \emph{Small evaluation sets.} The document-level detector AUC rests on 20 (MATRES) and 9 (TB-Dense) test documents. These are the benchmarks' standard splits---MATRES uses TE3-Platinum \citep{ning2018multi}, TB-Dense the fixed 22/5/9 partition of its 36-document corpus \citep{chambers2014dense}---so they cannot be enlarged without departing from the benchmark, but an AUC over 9 documents is weak evidence and we label it as such rather than defending it. The defense claims therefore rest on two results that are not subject to this caveat: the per-example constraint-decoding result, and the argument-drop detector, which is evaluated over the 871 RAMS test documents (AUC $0.90$). (6) \emph{Not pair-specific.} The trigger flips any pair it is attached to. (7) \emph{Stealth is expected, not novel.} The syntactic trigger's evasion of ONION follows known results \citep{qi2021hidden}. (8) \emph{Greedy, not optimal, decoding.} The mitigation is a greedy cycle-breaking heuristic, not a full ILP solve, and it reduces rather than eliminates the attack. (9) \emph{Retrained checkpoints.} The original poisoned checkpoints were not retained, so the camera-ready analyses of Sec.~\ref{sec:defense} (Table~\ref{tab:matched} and the backward-probability test) use models retrained from the same poisoned files and seeds. Their attack success is lower than in the original runs ($0.524$ against $0.612$ at 1\%), within the seed variation we already report, and we show both sets of numbers rather than replacing one with the other.

\section{Ethics}
\label{sec:ethics}
This work studies a data-poisoning vulnerability to motivate defenses. All data is public (MATRES, TempEval-3); no human subjects or private data are involved. The attack requires write access to training data; we pair it with a concrete, cheap, inference-time mitigation (constraint decoding) so that the disclosure is actionable. We view the task-structure defense, not the attack, as the contribution of lasting value.

\section*{Reproducibility}
All results derive from public data and released code (data loaders, poisoning, training, and evaluation scripts, plus the exact per-condition CSVs behind every table and figure). Seeds, model revisions, and splits are pinned; every number in this paper is regenerable from the released \texttt{results/} files. The camera-ready analyses are produced by \texttt{cr\_runs/run\_gpu.py} (retraining and per-pair dumps) and \texttt{cr\_runs/analyze.py} (CPU only).

\section*{Acknowledgments}
Part of this work was done while the author was affiliated with FLock.io. The author thanks the anonymous ARR reviewers and the area chair, whose comments led to the baselines of Section~\ref{sec:defense} and to the narrower claims of Sections~\ref{sec:threat} and~\ref{sec:formulation}. Generative AI assistants were used, under the author's direction, for code development, data analysis and drafting of text; the author verified the results and is responsible for all content.

\bibliography{custom}

\end{document}